\documentclass[runningheads]{llncs}
\usepackage[T1]{fontenc}
\usepackage{amsmath}
\usepackage{indentfirst}
\usepackage{multirow}
\usepackage[caption=false]{subfig}
\usepackage{newtxtext}       %
\usepackage[varvw]{newtxmath}       

\usepackage{graphicx}
\begin{document}
\title{Surface Roughness Effects on Gas-Surface Scattering in VLEO}
%
\titlerunning{Surface Roughness Effects on Gas-Surface Scattering in VLEO}
%
\author{Woonghwi Park\inst{1}\orcidID{0009-0000-3969-372X} \and
Eunji Jun\inst{1}\orcidID{0000-0001-7403-6784}}
\authorrunning{W. Park and E. Jun}
%
\institute{Department of Aerospace Engineering, Korea Advanced Institute of Science and Technology, Daejeon, 34141, Republic of Korea\\
\email{eunji.jun@kaist.ac.kr}}
\maketitle              
\begin{abstract}
Aerodynamic drag in very low Earth orbit (VLEO) is governed by momentum transfer between atmospheric particles and spacecraft surfaces. This momentum transfer depends on the incident velocity and the reflected velocity distribution, which is described by gas--surface interaction (GSI) models. Atomic oxygen (AO) scattering from amorphous silica is relevant to VLEO because AO is a major atmospheric species and amorphous silica is used in protective coatings on spacecraft surfaces. The reflected velocity distribution in these collisions is affected by surface roughness, which has been incorporated into GSI models through variations in local surface orientation. However, local surface orientation alone does not specify the arrangement of surface atoms encountered during a collision. This study uses reactive molecular dynamics (MD) simulations of 5 eV AO scattering from amorphous silica to examine how interactions with surface atoms affect the reflected velocity distribution. Trajectory analysis distinguishes between close contact (CC) and glancing contact (GL) according to how closely AO approaches surface atoms. CC trajectories approach a surface O or Si atom closely before reflection, whereas GL trajectories remain farther from both species. The two contact types exhibit different angular distributions and distributions of fractional energy transfer. To represent these differences, the Cercignani--Lampis--Lord (CLL) model is fitted separately to these distributions for CC and GL. The resulting reflected velocity distributions are combined to form a two-component CLL model. Compared with a single CLL model, the two-component CLL model better reproduces the MD angular distributions and distributions of fractional energy transfer across the fitted incidence angles.
\end{abstract}
\section{Introduction}
Operation in very low Earth orbit (VLEO) improves spatial resolution for Earth observation, but aerodynamic drag limits orbital lifetime~\cite{minton2021utility,appar2025gas,ko2023parametric}. In the free-molecular regime encountered in VLEO, atmospheric particles reach the spacecraft surface with negligible intermolecular collisions. Predicting drag therefore requires calculating the momentum transferred during gas--surface collisions~\cite{livadiotti2020review}. Because this momentum transfer depends on the incident and reflected velocities, the reflected velocity distribution should be described for given incident conditions~\cite{huh2025drag}. Gas--surface interaction (GSI) models provide this description by relating incident velocity and surface properties to the reflected velocity distribution~\cite{livadiotti2020review,moon2023performance}.

Atomic oxygen (AO) is a major atmospheric species in VLEO, and amorphous silica (SiO$_2$) is used in protective coatings on spacecraft surfaces~\cite{goto2025atomic,appar2025gas}. Silicon-containing spacecraft materials can also form silicon oxide passivating layers through reactions with AO~\cite{goto2025atomic}. Accurate modeling of AO scattering from amorphous silica is therefore important for predicting momentum transfer to spacecraft surfaces. The reflected velocity distribution in these collisions depends on both the incident conditions and the surface condition, including the composition and arrangement of surface atoms~\cite{livadiotti2020review}. Surface roughness affects this distribution through variations in local surface orientation, which are represented by a distribution of local surface slopes in the corrugated Cercignani--Lampis--Lord (CLL) model~\cite{park2025velocity}. However, local surface orientation alone does not specify the atomic arrangement encountered during a collision. On amorphous silica, this arrangement varies with the collision location and can affect how closely AO approaches surface atoms as well as its reflected velocity. Fitting a single GSI model to the overall reflected velocity distribution does not explicitly distinguish trajectories according to these interactions with surface atoms.

This study uses reactive molecular dynamics (MD) to follow individual trajectories of 5 eV AO scattering from amorphous silica, allowing the minimum distances to surface atoms and the reflected velocity to be examined for each trajectory. The trajectories are analyzed to investigate whether differences in how closely AO approaches surface atoms are associated with differences in the angular distributions and distributions of fractional energy transfer. The implications for GSI modeling are then examined by comparing a single CLL model with a two-component CLL model that separately represents two groups of trajectories identified through this analysis.

\section{Simulation Method}
Reactive MD simulations are used to follow individual AO trajectories and examine interactions between AO and surface atoms. The simulations use the ReaxFF parameter set developed by Fogarty et al. to describe interactions involving Si and O atoms~\cite{fogarty2010reactive}. To prepare the surface, crystalline silica is converted into bulk amorphous silica using the melt--quench process developed by Nguyen and Laird~\cite{nguyen2023generation}. In this procedure, $\beta$-cristobalite is heated to 8000 K at 1 atm using the van Beest--Kramer--van Santen (BKS) potential and then cooled to 298 K at 1 K/ps to form bulk amorphous silica.~\cite{van1990force} The bulk material is subsequently reheated to 4000 K, equilibrated for 200 ps, and cooled to 298 K at 1 K/ps. The resulting bulk material is cleaved to form a slab, and a vacuum region is introduced above the exposed surface. Before the AO scattering simulations, the surface is relaxed at 300 K using the Fogarty ReaxFF parameter set. Periodic boundary conditions are applied in the directions parallel to the surface, while the surface-normal direction is nonperiodic. Surface atoms within the bottom 2~\AA{} of the slab are frozen to keep the slab in a fixed position.

AO is launched toward the surface from positions distributed over a plane parallel to the surface, approximately 10~\AA{} above it. The incident energy is fixed at 5 eV. The incidence angle, measured from the surface normal, is varied over $\theta_i=30^\circ$, $45^\circ$, $60^\circ$, and $75^\circ$ to examine how the reflected velocities depend on incidence angle. Before each impact, the saved atomic positions and velocities of the prepared surface are restored to maintain the same initial surface conditions. During each collision, AO and the mobile atoms of the slab evolve in the microcanonical (NVE) ensemble without a thermostat. Each trajectory is simulated for 2 ps with a time step of 0.05 fs. At each incidence angle, 50,000 AO impacts are simulated. Across all four angles, 27,233 AO atoms are reflected in atomic form, and only their trajectories are used for trajectory analysis and GSI model fitting.

\section{Results and Discussion}
\begin{figure}[!ht]
\centering
\subfloat[Angular distribution.]{\includegraphics[width=0.4\textwidth]{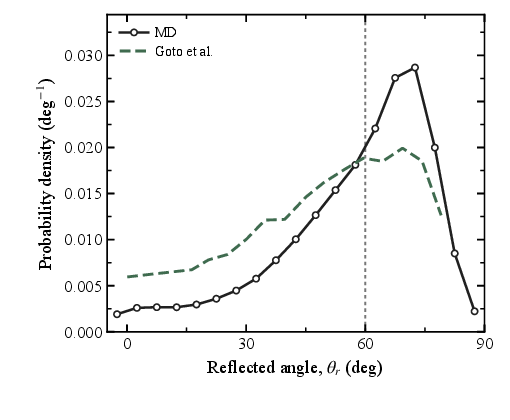}\label{fig:reference-angular}}\hfill
\subfloat[Mean fractional energy transfer.]{\includegraphics[width=0.4\textwidth]{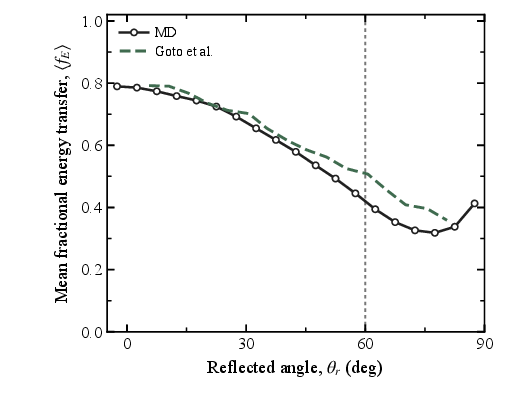}\label{fig:reference-energy}}
\Description{Two plots compare the angular distribution and mean fractional energy transfer from MD and the molecular beam experiment at an incidence angle of 60 degrees.}
\caption{Angular distributions and mean $f_E$ from MD and measurements by Goto et al. at $\theta_i=60^\circ$~\cite{goto2025atomic}. Vertical dashed lines mark the specular direction.}
\label{fig:reference}
\end{figure}

The angular distribution and mean fractional energy transfer obtained from MD are first compared with molecular beam measurements. Goto et al. measured AO scattering from AO-exposed BSF-30, a siloxane--polyimide material that develops a silicon oxide passivating layer with a composition close to SiO$_2$~\cite{goto2025atomic}. Their measurements therefore provide an experimental reference for the MD results. The reflected angle is defined as $\theta_r=\tan^{-1}(v_{r,y},v_{r,z})$, where $+y$ is the incident tangential direction and $+z$ is the outward surface normal. This angle describes the reflected velocity projected onto the plane of incidence, with specular reflection at $\theta_r=\theta_i$. Fractional energy transfer is defined as $f_E=(E_i-E_r)/E_i$, where $E_i$ and $E_r$ are the incident and reflected translational energies. Figure~\ref{fig:reference} compares the angular distribution and mean $f_E$ as a function of $\theta_r$ at $\theta_i=60^\circ$, with open circles denoting MD and green dashed curves denoting experiment. Both angular distributions peak near the specular direction, and the mean $f_E$ decreases with increasing $\theta_r$ in both MD and experiment. However, the MD angular distribution is more concentrated near the specular direction than the experimental angular distribution. This difference may reflect differences in composition and surface roughness between the simulated amorphous silica and AO-exposed BSF-30 surfaces. The comparison therefore shows qualitative agreement with the experiment, despite the difference in angular width.

\begin{figure}[!ht]
\centering
\includegraphics[width=0.4\textwidth]{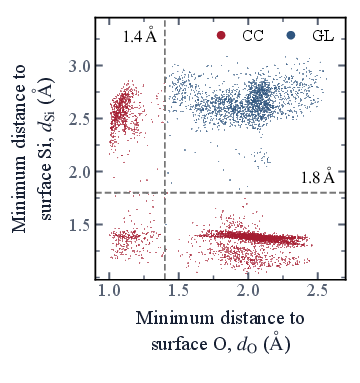}
\caption{Minimum distances to surface O and Si atoms at $\theta_i=60^\circ$. Dashed lines mark $d_{\mathrm O}=1.4$~\AA{} and $d_{\mathrm{Si}}=1.8$~\AA{}.}
\label{fig:contact}
\end{figure}

The MD distributions in Fig.~\ref{fig:reference} combine trajectories that encounter different arrangements of surface atoms. AO trajectories launched from different positions can therefore differ in how closely they approach surface atoms, even under the same incidence angle and energy. To examine these differences, Fig.~\ref{fig:contact} shows the minimum distances between AO and surface O and Si atoms at $\theta_i=60^\circ$. Each point represents one reflected trajectory. The horizontal and vertical axes show $d_{\mathrm O}=\min_t r_{\mathrm O}(t)$ and $d_{\mathrm{Si}}=\min_t r_{\mathrm{Si}}(t)$, respectively, where $r_{\mathrm O}(t)$ and $r_{\mathrm{Si}}(t)$ are the distances to the nearest surface O and Si atoms at time $t$. The points are concentrated in four regions, separated approximately by $d_{\mathrm O}=1.4$~\AA{} and $d_{\mathrm{Si}}=1.8$~\AA{}, as indicated by the dashed lines. Using these thresholds, a trajectory is classified as close contact (CC) if AO comes within 1.4~\AA{} of a surface O atom or 1.8~\AA{} of a surface Si atom. The remaining trajectories are classified as glancing contact (GL). The CC trajectories, shown in red, occupy the three regions corresponding to close approaches to surface O atoms, surface Si atoms, or both species. The GL trajectories, shown in blue, occupy the remaining region, in which AO stays outside both distance thresholds throughout the trajectory. The reflected AO represented in Fig.~\ref{fig:reference} are therefore separated into CC and GL in the following analysis to examine whether the two contact types have different reflected velocity distributions.

\begin{figure}[!ht]
\centering
\subfloat[Angular distributions.]{\includegraphics[width=0.46\textwidth]{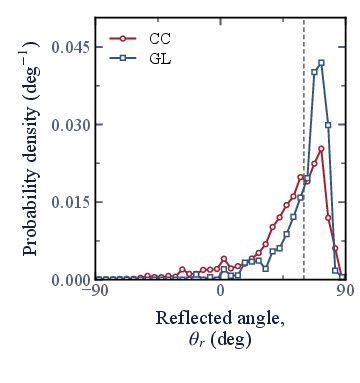}\label{fig:contact-angular}}\hfill
\subfloat[Distributions of $f_E$.]{\includegraphics[width=0.46\textwidth]{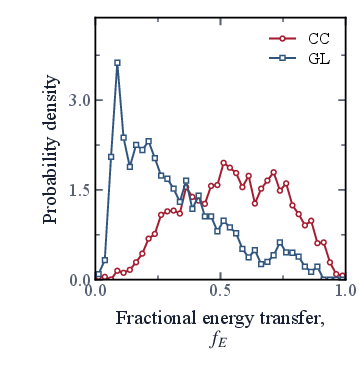}\label{fig:contact-energy}}
\caption{Angular distributions and distributions of $f_E$ for CC and GL at $\theta_i=60^\circ$, using the trajectories in Fig.~\ref{fig:contact}. Bin widths are $5^\circ$ in Fig.~\ref{fig:contact-angular} and 0.025 in Fig.~\ref{fig:contact-energy}. The dashed line in Fig.~\ref{fig:contact-angular} marks the specular direction.}
\label{fig:contact-distributions}
\end{figure}

Figure~\ref{fig:contact-distributions} compares the angular distributions and distributions of $f_E$ for CC and GL at $\theta_i=60^\circ$. Red circles denote CC and blue squares denote GL. In Fig.~\ref{fig:contact-angular}, the angular distributions peak at similar reflected angles, but the GL distribution is more concentrated around the peak, whereas the CC distribution extends farther toward smaller reflected angles. The distributions of $f_E$ in Fig.~\ref{fig:contact-energy} are calculated over all reflected angles within each contact type. The distribution for GL is concentrated at smaller $f_E$, whereas that for CC has a higher probability density at larger $f_E$. The mean values of $f_E$ are 0.553 for CC and 0.312 for GL. The closer approaches to surface atoms in CC are therefore associated with greater energy transfer to the surface on average and a broader angular distribution than in GL.

\begin{table}[!ht]
\caption{Fitted CLL parameter sets for the single CLL and two-component CLL models. Each set is shared across all four incidence angles.}
\label{tab:params}
\centering
\begingroup
\setlength{\tabcolsep}{5pt}
\renewcommand{\arraystretch}{1.15}
\begin{tabular}{|c|c|c|c|c|}
\hline
CLL model & Contact type & $\alpha_n$ & $\sigma_t$ & $T_{\mathrm{eff}}$ (K)\\
\hline
Single CLL & --- & 0.9333 & 0.2619 & 5704\\
\hline
\multirow{2}{*}{Two-component CLL} & CC & 0.9990 & 0.4357 & 6758\\
\cline{2-5}
 & GL & 0.8281 & 0.0917 & 4000\\
\hline
\end{tabular}
\endgroup
\end{table}

\begin{figure}[!ht]
\centering
\subfloat[$\theta_i=30^\circ$.]{\includegraphics[width=0.445\textwidth]{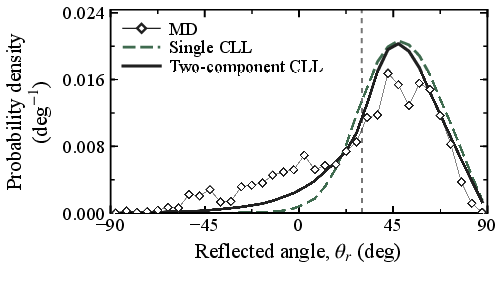}\label{fig:fit-a}}\hfill
\subfloat[$\theta_i=30^\circ$.]{\includegraphics[width=0.445\textwidth]{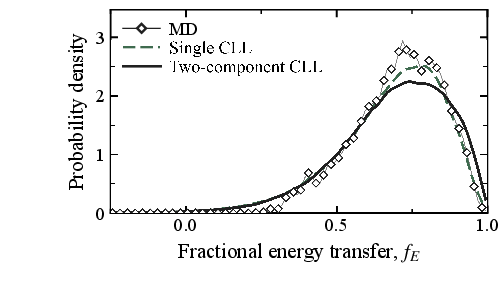}\label{fig:fit-b}}
\par\smallskip
\subfloat[$\theta_i=45^\circ$.]{\includegraphics[width=0.445\textwidth]{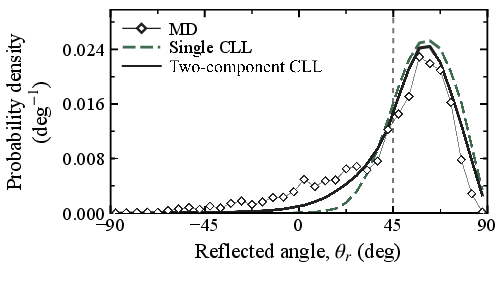}\label{fig:fit-c}}\hfill
\subfloat[$\theta_i=45^\circ$.]{\includegraphics[width=0.445\textwidth]{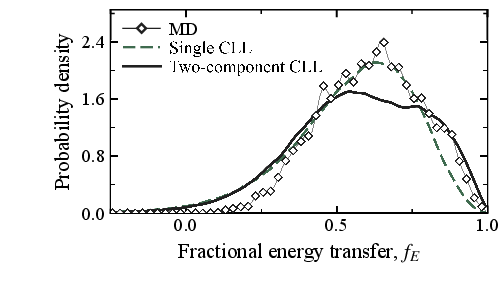}\label{fig:fit-d}}
\par\smallskip
\subfloat[$\theta_i=60^\circ$.]{\includegraphics[width=0.445\textwidth]{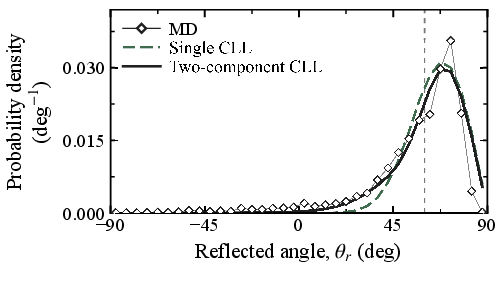}\label{fig:fit-e}}\hfill
\subfloat[$\theta_i=60^\circ$.]{\includegraphics[width=0.445\textwidth]{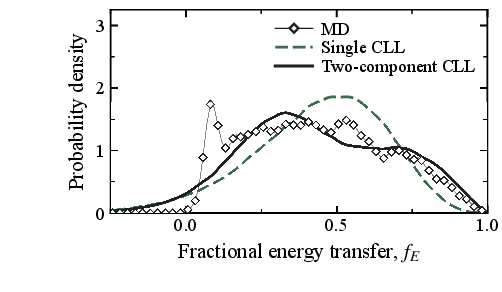}\label{fig:fit-f}}
\par\smallskip
\subfloat[$\theta_i=75^\circ$.]{\includegraphics[width=0.445\textwidth]{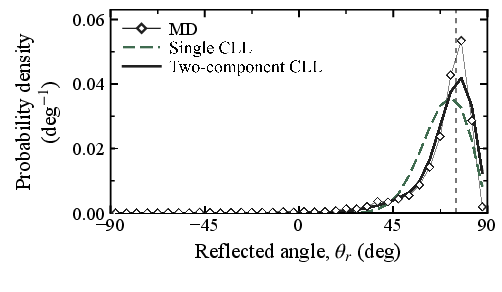}\label{fig:fit-g}}\hfill
\subfloat[$\theta_i=75^\circ$.]{\includegraphics[width=0.445\textwidth]{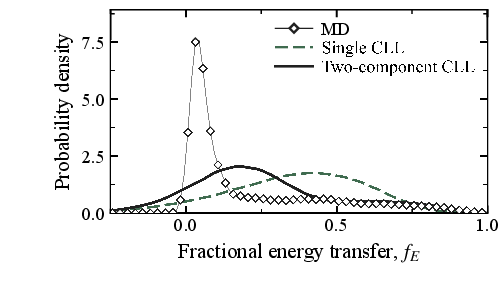}\label{fig:fit-h}}
\caption{Angular distributions (left) and distributions of $f_E$ (right), with $\theta_i=30^\circ$, $45^\circ$, $60^\circ$, and $75^\circ$ from top to bottom. Vertical gray dashed lines mark the specular direction.}
\label{fig:fit}
\end{figure}

To examine whether representing CC and GL separately improves agreement with the MD distributions, a single CLL model is compared with a two-component CLL model. The fitted CLL parameters are the normal energy accommodation parameter $\alpha_n$ and tangential momentum accommodation parameter $\sigma_t$~\cite{lord1991some}. The temperature used in the CLL model is also treated as a fitting parameter, denoted by $T_{\mathrm{eff}}$, rather than being fixed at the physical surface temperature~\cite{minton2021utility}. The single CLL model uses one fitted value of each parameter for all reflected AO, whereas the two-component CLL model uses separate fitted values for CC and GL. The reflected velocity distributions calculated for CC and GL are combined using their fractions among reflected AO in MD. The fitted values in Table~\ref{tab:params} remain fixed across all four incidence angles, whereas the CC and GL fractions vary with incidence angle. The smaller $\sigma_t$ fitted to GL, 0.0917 compared with 0.4357 for CC, represents greater retention of incident tangential momentum in GL on average.
Figure~\ref{fig:fit} compares the MD angular distributions and distributions of $f_E$ with those predicted by both CLL models. Diamonds denote MD, green dashed curves denote the single CLL model, and black solid curves denote the two-component CLL model. The MD angular distributions narrow and shift toward larger reflected angles as $\theta_i$ increases, with peaks beyond the specular angle at $30^\circ$--$60^\circ$ and near the specular direction at $75^\circ$. Both CLL models reproduce this shift and predict similar angular peaks at $30^\circ$ and $45^\circ$, but at $75^\circ$, the angular peak predicted by the two-component CLL model is closer to the MD peak than that predicted by the single CLL model.
The MD distributions of $f_E$ shift toward smaller $f_E$ as $\theta_i$ increases, and both CLL models reproduce this shift. At $30^\circ$ and $45^\circ$, the single CLL model predicts peak heights closer to MD than the two-component CLL model. At $60^\circ$ and $75^\circ$, however, the single CLL model predicts peaks at larger $f_E$ than MD, whereas the two-component CLL model predicts peak locations closer to MD. The two-component CLL model nevertheless does not reproduce the narrow, high peak at $75^\circ$. The CC fraction among reflected AO decreases from 0.717 at $30^\circ$ to 0.298 at $75^\circ$. The corresponding increase in the GL fraction is consistent with the shift toward smaller $f_E$, given the lower mean $f_E$ of GL relative to CC at $\theta_i=60^\circ$. In the two-component model, the incidence-angle dependence of the combined distribution reflects changes in both the component distributions and their relative fractions, even though the fitted parameter values remain fixed.
Table~\ref{tab:errors} compares both models with MD using $\widetilde W_1$, an approximation to the one-dimensional Wasserstein distance evaluated from corresponding quantiles between 0.02 and 0.98. Relative to the single CLL model, the two-component CLL model reduces both distances at every fitted incidence angle. The four-angle mean $\widetilde W_1$ decreases from 0.09375 to 0.05292 for $f_E$, a reduction of 43.6\%, and from $11.47^\circ$ to $8.51^\circ$ for $\theta_r$. These reductions suggest that the two-component CLL model better captures the changes in the reflected velocity distribution across the fitted incidence angles than the single CLL model. By representing CC and GL separately, the two-component model accounts for both their different scattering distributions and their changing relative fractions, while keeping the fitted parameter values for each contact type fixed.
\begingroup
\setlength{\intextsep}{4pt}
\begin{table}[!ht]
\caption{Distances $\widetilde W_1$ for the single CLL and two-component CLL models relative to MD in Fig.~\ref{fig:fit}. Mean denotes the four-angle average.}
\label{tab:errors}
\centering
\begin{tabular}{|c|r|r|r|r|}
\hline
 & \multicolumn{2}{c|}{Single CLL} & \multicolumn{2}{c|}{Two-component CLL}\\
\cline{2-3}\cline{4-5}
$\theta_i$ & $\widetilde W_1(f_E)$ & $\widetilde W_1(\theta_r)$ (deg) & $\widetilde W_1(f_E)$ & $\widetilde W_1(\theta_r)$ (deg)\\
\hline
$30^\circ$ & 0.04689 & 17.02 & 0.03756 & 12.98\\
$45^\circ$ & 0.06347 & 14.83 & 0.04940 & 10.91\\
$60^\circ$ & 0.07839 & 9.52 & 0.04020 & 7.06\\
$75^\circ$ & 0.18623 & 4.51 & 0.08451 & 3.08\\
Mean & 0.09375 & 11.47 & 0.05292 & 8.51\\
\hline
\end{tabular}
\end{table}
\endgroup

\section{Conclusions}
Reactive MD simulations of AO scattering from amorphous silica are used to examine how individual trajectories differ in their approach to surface atoms and their reflected velocities. MD reproduces the experimental near-specular peak in the angular distribution and the decrease in mean $f_E$ with increasing $\theta_r$. Analysis of the distances to surface O and Si atoms distinguishes CC and GL. CC has a broader angular distribution and a larger mean $f_E$ than GL. The CLL model is fitted separately to CC and GL, with each parameter set shared across the incidence angles examined. The reflected velocity distributions calculated for CC and GL are combined using their fractions among reflected AO. Compared with the single CLL model, the two-component CLL model improves agreement with the MD angular distributions and distributions of $f_E$ across the fitted incidence angles. Future work will focus on developing a GSI model that describes the angular distributions and distributions of $f_E$ for CC and GL more accurately than the CLL model used here.

\section*{Acknowledgments}
This work was supported by Korea Research Institute for defense Technology planning and advancement(KRIT) grant funded by the Korea government(DAPA(Defense Acquisition Program Administration)) (No. KRIT-CT-22-030, Reusable Unmanned Space Vehicle Research Center, 2026).
%
%
%
\bibliographystyle{splncs04}
\bibliography{ref}
\end{document}